\documentclass{article}
\usepackage{graphicx} % Required for inserting images
\usepackage{amsmath}
\usepackage{amssymb}
\usepackage{amsthm}
\usepackage{hyperref}
\usepackage{slashed}
\usepackage{mathtools}
\usepackage{comment}
\usepackage{leftindex}

\usepackage{dsfont}
\usepackage{tikz-cd}

\usepackage[toc,page,title,titletoc]{appendix}

\hypersetup{
    colorlinks = true,
   linktocpage = true,
    citecolor = {blue}
}

 \def\be{\begin{equation}}
\def\ee{\end{equation}}

\newtheorem{theorem}{Theorem}[section]
\newtheorem{lemma}{Lemma}[section]

\newtheorem{rem}{Remark}

\newtheorem{definition}{Definition}
\newtheorem{proposition}{Proposition}[section]

\title{Maurer-Cartan equation for the deformation of the OPE coefficients.}
\author{Andrei Grekov\\
Kavli Institute for the Physics and Mathematics of the Universe}
\date{}

\begin{document}

\maketitle

\begin{abstract}
    We use the QFT characterization by its OPE coefficients due to Stefan Hollands to describe the perturbation theory via the Maurer-Cartan equation of a certain dg-Lie algebra.   
\end{abstract}

\section{Introduction}
In volume 2 of their book \cite{CG} K.Costello and O.Gwilliam describe Lagrangian field theory on $M$ (usually a smooth manifold) with a space of fields $\mathcal{E}$ (in simplest cases, the space of sections of some vector bundle on $M$) and an action:
\begin{equation}
    S : \mathcal{E} \xrightarrow{} \mathbb{R}
\end{equation}
as a formal moduli problem, which is essentially the space of solutions of the Maurer-Cartan equation for a certain dg-Lie algebra ($/L_\infty$-algebra) understood in a way described below \cite{Hinich} (extensively studied in \cite{Lurie}, see also \cite{Getzler}, \cite{Manetti}, \cite{Kontsevich}). % They make use of the relation, between proven in and also studied in , 
%On the classical level, this goal is achieved by the use of the classical BV-formalism.
\subsection{Classical field theory}
On the classical level, they consider the derived critical locus of the action $S$, or in simple terms, the Koszul resolution of the zero locus of the equations of motion (EOM). These equations take the form of the Maurer-Cartan equation for a certain cyclic $L_\infty$ algebra $L$ associated with the action. Note: In most of the relevant cases, there is a simple, strict dg-Lie algebra model for it.\\
To study the classical perturbation theory, in other words, the space of infinitesimal deformations of a given classical solution to the EOM, we need to probe the simplicial set of solutions $MC(L)$ with a maximal ideal of an auxiliary Artinian dg-algebra. In other words, we consider a functor:
\begin{equation}
    \text{Art} \xrightarrow{} sSet
\end{equation}
from Artinian dg-algebras to simplicial sets, which assigns to every Artinian dg-algebra $R$ with a maximal ideal $m$ a simplicial set:
\begin{equation} \label{MCSset}
    \text{MC}(L \otimes m)
\end{equation}
Here we use Costello-Gwilliam notation for $\text{MC}(L \otimes m)$. It is a simplicial set, with $n$-simplex given by the elements:
\begin{equation}
    \alpha \in L \otimes m \otimes \Omega^\bullet(\Delta^n)
\end{equation}
of a cohomological degree 1, satisfying the Maurer-Cartan equation:
\begin{equation}
    d \alpha + \sum_{n \geq 2} \frac{1}{n!} l_n(\alpha,...,\alpha) = 0
\end{equation}
Such a functor, satisfying certain natural properties, is called a formal moduli problem.\\
An $L_\infty$-algebra can be equivalently encoded by a coalgebra (of polynomial functions on $L$ in a proper sense) with a coderivation $Q$, squared to zero. The odd symplectic form providing the cyclic structure allows us to rewrite the $Q^2 =0$ condition as:
\begin{equation} \label{classicalBV}
    \{S,S\} = 0
\end{equation}
Where $\{\cdot, \cdot \}$ is the corresponding odd Poisson bracket (BV bracket) and equation (\ref{classicalBV}) is called a classical master equation (or classical BV equation).\\
Note that if we would like to study the perturbation $I$ around a given field theory with an action $S_0$, satisfying:
\begin{equation}
    \{S_0,S_0\} = 0
\end{equation}
the equation (\ref{classicalBV}) becomes:
\begin{equation}
    \{S_0 + I, S_0 +I \} = 0
\end{equation}
which takes the form of the Maurer-Cartan equation:
\begin{equation} \label{classicalBVperturb}
    Q I + \frac{1}{2} \{ I, I \} = 0
\end{equation}
where:
\begin{equation}
    Q = \{S_0, \cdot\}
\end{equation}
\\

\subsection{Quantum field theory}
On the quantum level, the Lagrangian field theory is described by a quantum BV formalism. The equation (\ref{classicalBV}) is replaced with a Quantum Master Equation:
\begin{equation} \label{QME}
    \hbar \Delta S + \frac{1}{2} \{S,S\} = 0 
\end{equation}
The BV Laplacian $\Delta$ is an infinite-dimensional analog of the divergence operator for polyvector fields. Its precise definition requires regularization $\Delta_\Lambda$, leading to the replacement of the action $S$  with a family of functionals depending on the cutoff parameter $\Lambda$. 
The Poisson bracket also acquires the $\Lambda$ dependence through the relation:
\begin{equation}
    \{ F, G\}_\Lambda = \Delta_\Lambda (F G) - \Delta_\Lambda (F ) G - (-1)^{|F|} F\Delta_\Lambda(G)
\end{equation}
(The product and the grading are standard for the "polynomial" functions space).
So the equation (\ref{QME}) actually should be written as:
\begin{equation} \label{QMEreguralized}
    \hbar \Delta_\Lambda S_\Lambda + \frac{1}{2} \{S_\Lambda,S_\Lambda\}_\Lambda = 0 
\end{equation}
See \cite{CG} for details. \\
Note that if we consider a perturbation $I$ of a theory given by an action $S_0$, 
\begin{equation}
    \hbar \Delta S_0 + \frac{1}{2} \{S_0,S_0\} = 0 
\end{equation}
The equation (\ref{classicalBVperturb}) for $S_0 + I$ will now be replaced by:
\begin{equation} \label{QMEpertrubative}
    \hbar \Delta I + Q I + \frac{1}{2} \{ I , I \} = 0
\end{equation}
The equation (\ref{QMEreguralized}) still has the form of the Maurer-Cartan equation as $\Delta_\Lambda$ is a differential for the bracket $\{ \cdot, \cdot\}_\Lambda$. One wonders can it be considered as just another case of the general relation between dg-Lie algebras and deformation theory, discussed above. If so, can this relation be seen explicitly for more general QFT, which do not possess a Lagrangian description? In this small article we aim to find the dg-Lie algebra description for the deformation of QFT's given by their OPE coefficients. 

\subsection{Relation to other works}
A similar approach for topological strings was developed in \cite{HofmanMa}. Their equations 35-37 are analogous to ours (\ref{MCOPE}), (\ref{MCorderk}). See also \cite{Zeitlin} for kindred observations in 2d CFT. \cite{Justin} is another important paper that considers the OPE of the deformed QFT and explores the corresponding $L_\infty$ structure, but similarly to \cite{CG} starting from the Lagrangian formulation. 

\section{QFT description through OPE coefficients.}
As was mentioned in the introduction, our goal is to describe the deformation theory around non-Lagrangian QFT by a certain dg-Lie algebra. To achieve this, we are going to employ the approach developed by S.Hollands in \cite{Hol}. We will briefly recall it in this section.\\

\subsection{OPE}
The product of two local operators in a given QFT $\mathcal{O}_a$ and $\mathcal{O}_b$ inserted at the points $x_1 \in M$ and $x_2 \in M$ can be expanded as a sum:
\begin{equation} \label{OPE}
    \mathcal{O}_a(x_1) \mathcal{O}_b(x_2) = \sum_{c} C_{ab}^c(x_1, x_2) \mathcal{O}_c(x_2)
\end{equation}
Quantities $C_{ab}^c(x_1, x_2)$ are called OPE coefficients (Operator product expansion coefficients). 
The indices $a,b,c$ label local operators in our theory. Let's denote the vector space of such operators by the letter $V$. For example, for the free scalar theory, this space is spanned by the products of derivatives of the field $\phi$ at point 0. \\
The OPE coefficients $C_{ab}^c(x_1, x_2)$ can then be seen as matrix elements of an operator:
\begin{equation}
    \mathcal{C}(x_1, x_2) : V \otimes V \xrightarrow{} V
\end{equation}
(Strictly speaking the image of $\mathcal{C}$ is the completion $\bar{V}$ of $V$ as OPE expansion can be infinite. But we will address this in the main body of the text.)
As the product (\ref{OPE}) is associative, $\mathcal{C}$ must satisfy the constraint in $\text{End}(V \otimes V \otimes V)$:
\begin{equation} \label{OPEAss}
    \mathcal{C}(x_2,x_3) \big(\mathcal{C}(x_1, x_2) \otimes \text{id}  \big) = \mathcal{C}(x_1, x_3) \big( \text{id} \otimes \mathcal{C}(x_2, x_3) \big)
\end{equation}
for $x_1, x_2, x_3$ such that: $r_{12} < r_{23} < r_{13}$. Where $r_{ij} = |x_i - x_j|$. The author of \cite{Hol} argued that all the "higher associativity constraints" arising from repeated products reduce to (\ref{OPEAss}). In the papers \cite{Hol}, \cite{HH} the authors also argued that OPE coefficient should satisfy additional set of requirements: Hermitian conjugation, Euclidean invariance, scaling, identity element, etc. (called $C1-C7$) to define a physical QFT. We mostly focus on associativity (\ref{OPEAss}) in this note and return to Hermitian conjugation, Euclidean invariance and scaling in section \ref{sec:axioms}. The identity element and symmetry axioms are left for future works.
Of course, the theory might also possess nontrivial non-local operators, and it will not be fully described by the OPE coefficients. We leave this question aside here.\\

\subsection{Perturbation theory for OPE coefficients}
In order to study the perturbation of a given set of OPE coefficients $\mathcal{C}_0$, satisfying (\ref{OPEAss}), by a formal power series $\mathfrak{S}$:
\begin{equation} \label{deformation}
    \mathcal{C} = \mathcal{C}_0 + \mathfrak{S},
\end{equation}
the author of \cite{Hol} introduced the position-dependent analog of the Hochschild complex. Here is how it looks.
For each non-negative integer $n$, consider first a domain:
\begin{equation}
    \mathcal{F}_n = \{ (x_1,..,x_n) \in M_n \, | \, \, r_{1, i-1} < r_{i-1, i} < r_{i-2,i}<...< r_{1, i}, \, \  1 < i \leq n \}
\end{equation}
where
\begin{equation}
    M_n = \{(x_1,...,x_n) \in M^n \, | \, x_i \neq x_j, \, 1 \leq i < j \leq n \}
\end{equation}
%Define $\Omega^n(V)$ to be the set of all real analytic functions $f$ on the domain $\mathcal{F}_n$ that are valued in the linear maps:
%\begin{equation}
%    f(x_1,..,x_n) : V \otimes... \otimes V \xrightarrow{} V
%\end{equation}
We assume, as in \cite{Hol}, that $V$ is graded by a countable discrete set of labels
(e.g.\ dimension and spin) with finite-dimensional graded pieces,
\begin{equation} \label{Vgrading}
    V = \bigoplus_{\Delta \in I} V_\Delta, \qquad \dim V_\Delta < \infty ,
\end{equation}
and we write $\pi_\Delta$ for the projection onto $V_\Delta$ and
$\overline{V} = \prod_{\Delta \in I} V_\Delta$ for the completion of $V$.
Since an OPE (\ref{OPE}) generally has infinitely many non-zero terms,
$\mathcal{C}_0(x_1,x_2)$ maps $V\otimes V$ to $\overline{V}$ rather than to $V$.
Define $\Omega^n(V)$ to be the set of all functions $f$ on the domain $\mathcal{F}_n$
valued in the linear maps
\begin{equation}
    f(x_1,..,x_n) : V \otimes... \otimes V \xrightarrow{} \overline{V},
\end{equation}
such that every component $\pi_\Delta f(x_1,\dots,x_n)(v_1,\dots,v_n)$ is a real analytic
function on $\mathcal{F}_n$.

The complex $\Omega^\bullet(V)$ has a differential $b$:
\begin{equation}
    b: \, \Omega^n(V) \xrightarrow{} \Omega^{n+1}(V)
\end{equation}
given by:
\begin{multline} \label{differential}
    (-1)^{n-1}(b f)(x_1,..., x_{n+1}): = \mathcal{C}_0(x_1, x_{n+1})\big( \text{id} \otimes f(x_2,...,x_{n+1})\big) + \\+
    \sum_{i=1}^n (-1)^i f(x_1,...,\hat{x}_i,...,x_{n+1}) \big( \text{id}^{i-1} \otimes \mathcal{C}_0(x_i, x_{i+1}) \otimes id^{n-i} \big) + \\
    + (-1)^{n+1} \mathcal{C}_0(x_{n}, x_{n+1}) (f(x_1,...,x_n) \otimes \text{id})
\end{multline}
The corresponding cohomology will be denoted as:
\begin{equation}
    \mathrm{H}^n(V, \mathcal{C}_0) = \frac{Z^n(V, \mathcal{C}_0)}{B^n(V, \mathcal{C}_0)} = \frac{\{ \mathrm{ker} \, b : \, \Omega^n(V) \xrightarrow{} \Omega^{n+1}(V)  \}}{\{ \mathrm{Im} \, b : \, \Omega^{n-1}(V) \xrightarrow{} \Omega^{n}(V)  \}}
\end{equation}
The author of \cite{Hol} showed that a solution of (\ref{OPEAss}) with $\mathcal{C}$ given by (\ref{deformation}) to the linear order in $\mathfrak{S}$ is equivalent to:
\begin{equation}
    b \mathfrak{S} = 0
\end{equation}
where $\mathfrak{S}$ is seen as an element of $\Omega^2(V)$.
The physically equivalent deformations (related by field redefinitions) differ by the element in the image of $b$. Hence, the linear deformations of the  OPE coefficients $\mathcal{C}_0$ are in one-to-one correspondence with the elements of the cohomology group $\mathrm{H}^2(V, \mathcal{C}_0)$.\\
Our goal in the next section will be to encode the results of \cite{Hol} in the form of the solution to the Maurer-Cartan equation for a certain dg-algebra analogous to the treatment (\ref{MCSset}) from \cite{CG}.

\section{dg-Lie algebra structure}
The usual Hochschild complex (shifted by 1) $C^n(A,A)$ for an associative algebra $A$ over field $k$:
\begin{equation} \label{Hoch}
    C^n(A,A) = \mathrm{Hom}(A^{\otimes n}, A)
\end{equation}
controlling its deformations, enjoys the dg-Lie algebra structure provided by the Gerstenhaber bracket \cite{Gersten}. Formal deformations of the associative algebra $A$ correspond to solutions of its Maurer-Cartan equation.\\
In this section we are going to introduce the same structure on the position-dependent Hochschild complex $\Omega^n(V)$. The corresponding Maurer-Cartan equation will be the equation that the deformation $\mathfrak{S}$ from (\ref{deformation}) satisfies. Our treatment is similar to the construction of $G$-algebras studied in \cite{GV}.
As in the usual Hochschild cohomology case, for the grading of the bracket to be zero, the complex needs to be shifted by 1, so we introduce:
\begin{equation}
    C^\bullet(V): = \Omega^\bullet(V)[1]
\end{equation}
so that $C^n(V): = \Omega^{n+1}(V)$. For a function $f \in \Omega^n(V)$ we will denote its degree in $C^\bullet(V)$ by $n'$, so $n' = n-1$.\\
Following \cite{Gersten}, we first introduce the pre-Lie product:
\begin{equation}
    \circ :\,  \Omega^{p}(V) \otimes \Omega^{q}(V) \xrightarrow{} \Omega^{p+q-1}(V)
\end{equation}
given by:
\begin{equation}
    f \circ g = \sum_{i = 0}^{p-1} (-1)^{i(q-1)} f \circ_i g
\end{equation}
where $f \circ_i g$ on the arbitrary set of points $x_1,..., x_{p+q-1}$ and an arbitrary set of vectors $v_1,...,v_{p+q -1}$ of $V$ as:
\begin{multline} \label{composition}
    (f \circ_i g) (x_1,...,x_{p+q-1}| v_1,...,v_{p+q-1}) = \\ =
    f(x_1,...,x_i, x_{i+q},..., x_{p+q-1} | v_1,..., v_i, g_{iq}, v_{i+q+1},..., v_{p+q-1})
\end{multline}
where we used the notations:
\begin{equation}
    g_{iq} = g(x_{i+1},..., x_{i+q} \,| \, v_{i+1},..., v_{i+q})
\end{equation}

Two remarks are in order before $f\circ_i g$ can be regarded as an element of
$\Omega^{p+q-1}(V)$. First, the argument $g_{iq}$ lies in $\overline{V}$, so the right-hand
side of (\ref{composition}) is to be read as the series
\begin{gather} \label{compositionseries}
    (f \circ_i g) (x_1,...,x_{p+q-1}| v_1,...,v_{p+q-1}) = \\
    = \sum_{\Delta \in I}
    f(x_1,...,x_i, x_{i+q},..., x_{p+q-1} | v_1,..., v_i, \pi_\Delta g_{iq}, v_{i+q+1},..., v_{p+q-1}), \nonumber
\end{gather}
whose convergence is discussed in Definition \ref{def:admissible} below. Second, the two
factors are evaluated on sub-configurations of $(x_1,\dots,x_{p+q-1})$, and we must make sure
that these lie in the domains on which $f$ and $g$ are defined. This is the content of the lemma proven in \hyperref[sec: Appendix D]{Appendix D}.

The Lie bracket on $C^\bullet(V)$ then given by the formula:
\begin{equation} \label{bracket}
    [f,g] = f \circ g - (-1)^{(p-1)(q-1)} g \circ f
\end{equation}
for $f \in \Omega^p(V)$, $g \in \Omega^q(V)$.
For general $f$ and $g$ the series (\ref{compositionseries}) need not converge, so the bracket
(\ref{bracket}) is not defined on all of $\Omega^\bullet(V)$. As in \cite{Hol}, where the
differential $b$ is only considered on its domain of definition, we restrict to a subspace on
which the required series converge. Following Definition 3.1 of \cite{Hol}, a series over the labels
$\Delta\in I$ is summed in order of increasing dimension, i.e.\ as the limit of the partial sums over
$\dim\Delta\le N$.

\begin{definition} \label{def:admissible}
    Let $f\in\Omega^p(V)$, $g\in\Omega^q(V)$ and $0\le i\le p-1$. We say that $f$ and $g$ are
    \emph{composable at $i$} if, for every $\Delta'\in I$ and all $v_1,\dots,v_{p+q-1}\in V$, the
    $\pi_{\Delta'}$-component of the series (\ref{compositionseries}), summed in order of increasing
    dimension, converges uniformly on compact subsets of $\mathcal{F}_{p+q-1}$, and its sum is real
    analytic there. (By Lemma \ref{lem:domains} every term is defined.) A graded subspace
    $\mathfrak{g}^\bullet = \bigoplus_n \mathfrak{g}^n \subset \Omega^\bullet(V)$ is called
    \emph{admissible} if
    \begin{enumerate}
        \item[(i)] $\mathcal{C}_0 \in \mathfrak{g}^2$;
        \item[(ii)] any $f,g\in\mathfrak{g}$ are composable at every $i$, and
        $f\circ_i g\in\mathfrak{g}$;
        \item[(iii)] for any $f,g,h\in\mathfrak{g}$ and each of the three cases of Lemma
        \ref{techLemma}, every connected component of $\mathcal{F}_{p+q+r-2}$ contains a non-empty open
        subset on which the double series over the two intermediate labels
        $(\Delta_1,\Delta_2)\in I\times I$ underlying both sides of the identity converges absolutely.
    \end{enumerate}
\end{definition}

Conditions (i)--(ii) for $\mathcal{C}_0$ itself, i.e.\ the convergence of $\mathcal{C}_0\circ_i\mathcal{C}_0$
on $\mathcal{F}_3$, are part of the physical input: they state that the left- and right-hand sides of
(\ref{OPEAss}) converge, as established in perturbation theory in \cite{HHK}, \cite{HH}. For the question of convergence of OPE coefficients in CFT one can also see \cite{Rychkov}. Condition (iii)
is only needed locally, because the identities can then be continued analytically:

\begin{lemma} \label{lem:analyticcont}
    Let $\mathfrak{g}$ be admissible and $f,g,h\in\mathfrak{g}$. Then the identities of Lemma
    \ref{techLemma} hold on all of $\mathcal{F}_{p+q+r-2}$.
\end{lemma}
\begin{proof}
    By (ii), applied twice, each side of each identity is a real analytic function on
    $\mathcal{F}_{p+q+r-2}$, given by two successive single sums; the domains are correct by Lemma
    \ref{lem:domains}. By the computation of Appendix B, the terms of the two sides with given
    intermediate labels $(\Delta_1,\Delta_2)$ coincide, so the two sides are the two iterated sums of the
    same double series. On the open set of condition (iii) this double series converges absolutely, so
    both iterated sums equal its sum and the two sides agree there. A real analytic function that
    vanishes on a non-empty open subset of a connected open set vanishes on all of it; hence the two
    sides agree on every connected component of $\mathcal{F}_{p+q+r-2}$.
\end{proof}

\begin{rem} \label{rem:freefield}
    Condition (iii) cannot be strengthened to absolute convergence on all of $\mathcal{F}_{p+q+r-2}$:
    that fails already for the free massless scalar field $\phi$ in $D=4$, with
    $\langle\phi(x)\phi(y)\rangle = (4\pi^2)^{-1}|x-y|^{-2}$. Take, in a plane,
    $x_1=(0,0)$, $x_2=(1,0)$, $x_3=(3,0)$, $x_4=(3,4)$, which lie in $\mathcal{F}_4$, and evaluate the disjoint
    composition $(\mathcal{C}_0\circ_1\mathcal{C}_0)\circ_0\mathcal{C}_0$ on $(\phi,1,\phi,1)$, projected onto
    the identity. The inner coefficients Taylor-expand $\phi(x_1)$ about $x_2$ and $\phi(x_3)$ about $x_4$
    (axiom C4 of \cite{Hol}), and the outer one gives the two-point functions of the derivatives. The
    contribution of intermediate dimensions $(n+1,m+1)$ is $(4\pi^2)^{-1}a_{nm}$, where $a_{nm}$ is the
    Taylor coefficient of $t^ns^m$ in
    \begin{equation}
        F(t,s) = \big|x_2 + t(x_1-x_2) - x_4 - s(x_3-x_4)\big|^{-2} = \frac{1}{(2+t)^2 + (4-4s)^2}.
    \end{equation}
    If $\sum_{n,m}|a_{nm}|$ converged, $F$ would be holomorphic on the open unit bidisc. But its
    denominator vanishes at $t = -(2+4\mathrm{i})/5$, $s = (4-2\mathrm{i})/5$, where $|t|=|s|=2/\sqrt5<1$:
    the complexified squared distance vanishes on the complex null cone, inside the region allowed by
    the real distances. Both iterated sums, and the sum by total dimension used in axiom C5 of
    \cite{Hol} (the configuration lies in its domain $D[\{\{1,2\},\{3,4\}\}]$), converge to
    $F(1,1) = 1/9 = r_{13}^{-2}$, as they must. On the other hand, for collinear configurations
    $x_k = (\xi_k,0)$ with $\xi_1<\xi_2<\xi_3<\xi_4$ in $\mathcal{F}_4$ and $r_{12}+r_{34}<r_{24}$, such as
    $\xi = (0,1,3,10)$, the denominator is the square of $-r_{24} - t\,r_{12} + s\,r_{34}$, which has no zero
    for $|t|,|s|\le 1$. Then $F$ is holomorphic on a neighborhood of the closed unit bidisc, the double
    series converges absolutely, and by continuity this persists on an open neighborhood of the
    configuration: this is the open set required in (iii).
\end{rem}

\begin{theorem} \label{thm:dgla}
    Let $\mathfrak{g}^\bullet\subset\Omega^\bullet(V)$ be admissible. Then the bracket
    (\ref{bracket}) endows $\mathfrak{g}^\bullet[1]$ with the structure of a dg-Lie algebra with
    differential $b = [\mathcal{C}_0, -]$. In other words, $[-,-]$ satisfies the graded Jacobi identity:
    \begin{equation}
        (-1)^{p'r'}[[f,g],h] + (-1)^{q'p'}[[g,h],f] + (-1)^{q' r'} [[h,f],g] = 0,
    \end{equation}
    and $b$ is a derivation of the bracket with $b^2 = 0$.
\end{theorem}
\begin{proof}
    By (ii), $\mathfrak{g}$ is closed under $\circ$, hence under the bracket and under
    $b = [\mathcal{C}_0,-]$, and by Lemma \ref{lem:domains} all compositions are defined on the
    correct domains. By direct calculation, the differential (\ref{differential}) is the bracket
    with $\mathcal{C}_0$:
    \begin{equation} \label{diffbracket}
        b = [\mathcal{C}_0, -].
    \end{equation}
    The Jacobi identity is proven in \hyperref[AppA]{Appendix A}; by Lemma \ref{lem:analyticcont}, the
    pointwise identities of Lemma \ref{techLemma} used there hold on $\mathfrak{g}$. The Jacobi identity
    then implies that $b$ is a derivation, and $b^2 = \frac12[[\mathcal{C}_0,\mathcal{C}_0],-] = 0$
    by (\ref{BVOPE}) for $\mathcal{C}_0$.
\end{proof}
Now we are ready to apply this result to the study of the OPE coefficients. By a simple direct calculation, one sees that:
\begin{theorem}
    Equation (\ref{OPEAss}) can be written as:
    \begin{equation} \label{BVOPE}
        [\mathcal{C}, \mathcal{C}] = 0
    \end{equation}
\end{theorem}
So it takes the form, similar to the classical master equation (\ref{classicalBV}). Similarly to (\ref{classicalBVperturb}) the equation for the formal deformation $\mathfrak{S}$ (\ref{deformation}) will then take the form of the Maurer-Cartan equation for $C^\bullet(V)$:
\begin{equation} \label{MCOPE}
    b \mathfrak{S} + \frac{1}{2} [\mathfrak{S}, \mathfrak{S}] = 0
\end{equation}
Here $\mathfrak{S}$ is a formal power series in a coupling $\lambda$,
$\mathfrak{S} = \sum_{k\ge1}\lambda^k\mathfrak{S}_k$ with $\mathfrak{S}_k\in\mathfrak{g}^2$, i.e.\
an element of $\mathfrak{g}^\bullet[1]\otimes\lambda\mathbb{C}[[\lambda]]$. At order $\lambda^k$,
(\ref{MCOPE}) reads
\begin{equation} \label{MCorderk}
    b\,\mathfrak{S}_k = -\frac{1}{2}\sum_{j=1}^{k-1}[\mathfrak{S}_j,\mathfrak{S}_{k-j}],
\end{equation}
which only involves finitely many compositions at each order. This is the recursive system
$b\,\mathcal{C}_k = w_k$ of \cite{Hol} (eq.~(5.10) there), with the quadratic term $w_k$ written as a
sum of brackets: explicitly,
$-\frac12\sum_{j=1}^{k-1}[\mathfrak{S}_j,\mathfrak{S}_{k-j}] = -w_k$ with $w_k$ as in \cite{Hol},
and on $\Omega^2(V)$ our $b$ is minus the differential of \cite{Hol} because of the factor
$(-1)^{n-1}$ in (\ref{differential}). The obstruction to solving (\ref{MCorderk}) is the class of its right-hand side
in $\mathrm{H}^3(V,\mathcal{C}_0)$, which is closed by the Jacobi identity.

One can now introduce the notion of the formal moduli problem, analogously to the setup from the Introduction (\ref{MCSset}).\\
Note that degree zero elements of our dg-Lie algebra $\psi \in C^0(V)$ (which correspond to symmetries) act on solutions by field redefinitions (resembling gauge freedom action):
\begin{equation}
    \delta_\psi \mathfrak{S} = - b \psi + [\psi, \mathfrak{S}]
\end{equation}
where
\begin{equation}
    [\psi,\mathfrak{S}](x_1,x_2) = \psi(x_2)\mathfrak{S}(x_1, x_2) - \mathfrak{S}(x_1, x_2)( \psi(x_1) \otimes \text{id}) - \mathfrak{S}(x_1, x_2)(\text{id} \otimes \psi(x_2))
\end{equation}
Despite the fact that formulas obtained resemble the classical BV formalism, we are actually dealing with the quantum field theory, so we would expect some form of regularization to be necessary for the equations (\ref{BVOPE}) and (\ref{MCOPE}) to make sense. The author of \cite{Hol}, however, treats it differently from the standard approach (see \cite{NSVV} for a good exposition specifically for the OPE). See the follow-up papers \cite{HHK}, \cite{HH}, \cite{HO}.\\

\subsection{Gauge theories}
For gauge theories, \cite{Hol} (Section 6) adds a BRST operator to the data. The space $V$ carries
the Bose/Fermi grading $\gamma$, $\gamma^2=\mathrm{id}$; we write $|v|\in\mathbb{Z}_2$ for the parity of a
homogeneous $v\in V$, so that $\gamma v = (-1)^{|v|}v$. The BRST operator $s:V\to V$ satisfies
\begin{equation} \label{BRSTnil}
    s^2 = 0, \qquad \gamma s + s\gamma = 0,
\end{equation}
and the OPE coefficients, which are even ($\mathcal{C}(\gamma\otimes\gamma) = \gamma\,\mathcal{C}$), are required to be BRST invariant
(eq.~(6.4) of \cite{Hol}):
\begin{equation} \label{BRSTinv}
    s\,\mathcal{C}(x_1,x_2) = \mathcal{C}(x_1,x_2)(s\otimes\mathrm{id}) + \mathcal{C}(x_1,x_2)(\gamma\otimes s).
\end{equation}
(There is in addition a ghost-number grading $g$, with $sg = (g+\mathrm{id})s$ and $\mathcal{C}$ of ghost
number zero; all constructions below preserve it, and it plays no role in the signs.)
Under a perturbation, the BRST operator is deformed together with the OPE coefficients,
$s(\lambda) = s_0 + \sum_{i\ge1}\lambda^i s_i$ \cite{Hol}. Hence the correct generalization of
(\ref{MCOPE}) is not obtained by adding a fixed operator $Q_{BRST}$ to $b$. Instead, $s$ and
$\mathcal{C}$ combine into a single Maurer-Cartan element, exactly as the differential and the
product of a dg-algebra do in its Hochschild complex.

Call $f\in\Omega^p(V)$ homogeneous of parity $\epsilon_f\in\mathbb{Z}_2$ if
$\gamma f(x_1,\dots,x_p)(\gamma\otimes\dots\otimes\gamma) = (-1)^{\epsilon_f} f(x_1,\dots,x_p)$, and assign
to it the degree
\begin{equation}
    |f| := p - 1 + \epsilon_f \pmod 2 .
\end{equation}
For homogeneous $f\in\Omega^p(V)$, $g\in\Omega^q(V)$ we modify (\ref{composition}), the pre-Lie
product and the bracket by Koszul signs:
\begin{multline} \label{compositiongraded}
    (f \circ_i g) (x_1,...,x_{p+q-1}| v_1,...,v_{p+q-1}) = (-1)^{\epsilon_g(|v_1|+\dots+|v_i|)}\times \\
    \times f(x_1,...,x_i, x_{i+q},..., x_{p+q-1} | v_1,..., v_i, g_{iq}, v_{i+q+1},..., v_{p+q-1}),
\end{multline}
\begin{equation} \label{bracketgraded}
    f\circ g = (-1)^{(q-1)\epsilon_f}\sum_{i=0}^{p-1}(-1)^{i(q-1)}f\circ_i g, \qquad
    [f,g] = f\circ g - (-1)^{|f||g|}g\circ f.
\end{equation}
For even cochains ($\epsilon_f = \epsilon_g = 0$) these reduce to the formulas of Section 3, with
$|f| = p'$. Note that $f\circ_i g$ has parity $\epsilon_f+\epsilon_g$, and that the domains and the
positions of the points are exactly as in the ungraded case, so Lemma \ref{lem:domains} applies
unchanged. Elements of $\Omega^1(V)$ are evaluated at a single point, which we suppress for the
position-independent operator $s$.

\begin{proposition} \label{prop:BRST}
    \begin{enumerate}
        \item[(a)] The bracket (\ref{bracketgraded}) is graded antisymmetric and satisfies the graded
        Jacobi identity with respect to the degree $|\cdot|$. (On an admissible subspace, as in
        Definition \ref{def:admissible}.)
        \item[(b)] Let $\Pi = s + \mathcal{C}$ with $s\in\Omega^1(V)$ odd and $\mathcal{C}\in\Omega^2(V)$ even,
        so that $|s| = |\mathcal{C}| = 1$. Then
        \begin{equation}
            [\Pi,\Pi] = [s,s] + 2[s,\mathcal{C}] + [\mathcal{C},\mathcal{C}],
        \end{equation}
        with the three terms lying in $\Omega^1(V)$, $\Omega^2(V)$ and $\Omega^3(V)$ respectively and
        \begin{align}
            [s,s] &= 2\,s^2, \\
            [s,\mathcal{C}](x_1,x_2) &= -\Big( s\,\mathcal{C}(x_1,x_2) - \mathcal{C}(x_1,x_2)(s\otimes\mathrm{id})
                - \mathcal{C}(x_1,x_2)(\gamma\otimes s)\Big), \\
            [\mathcal{C},\mathcal{C}](x_1,x_2,x_3) &= 2\,\mathcal{C}(x_2,x_3)\big(\mathcal{C}(x_1,x_2)\otimes\mathrm{id}\big) \nonumber\\
                &\quad - 2\,\mathcal{C}(x_1,x_3)\big(\mathrm{id}\otimes\mathcal{C}(x_2,x_3)\big).
        \end{align}
        Hence $[\Pi,\Pi]=0$ is equivalent to $s^2 = 0$, (\ref{BRSTinv}) and (\ref{OPEAss}) together.
    \end{enumerate}
\end{proposition}
\begin{proof}
    (a) is proven in \hyperref[AppC]{Appendix C}.
    (b) Since $|s| = |\mathcal{C}| = 1$, $[s,s] = 2\,s\circ s$, $[\mathcal{C},\mathcal{C}] = 2\,\mathcal{C}\circ\mathcal{C}$
    and $[s,\mathcal{C}] = s\circ\mathcal{C} + \mathcal{C}\circ s$. From (\ref{compositiongraded})--(\ref{bracketgraded}):
    $s\circ s = s^2$; $\mathcal{C}\circ\mathcal{C} = \mathcal{C}\circ_0\mathcal{C} - \mathcal{C}\circ_1\mathcal{C}$, which is
    the stated expression since $\mathcal{C}$ is even; $s\circ\mathcal{C} = (-1)^{(2-1)\cdot 1}s\,\mathcal{C} = -s\,\mathcal{C}$;
    and $\mathcal{C}\circ s = \mathcal{C}\circ_0 s + \mathcal{C}\circ_1 s
    = \mathcal{C}(s\otimes\mathrm{id}) + \mathcal{C}(\gamma\otimes s)$, the $\gamma$ being the Koszul sign
    $(-1)^{|v_1|}$ of (\ref{compositiongraded}).
\end{proof}

Now perturb $\Pi_0 = s_0 + \mathcal{C}_0$ by $\Sigma = \sigma + \mathfrak{S}$, with $\sigma\in\Omega^1(V)$ odd and
position independent (the deformation $\sigma = \sum_{i\ge1}\lambda^i s_i$ of the BRST operator) and
$\mathfrak{S}\in\Omega^2(V)$ even (the deformation of the OPE coefficients). Define
\begin{equation}
    \delta := [\Pi_0,-] = B + b, \qquad B := [s_0,-], \quad b := [\mathcal{C}_0,-].
\end{equation}
By Proposition \ref{prop:BRST}, $[\Pi_0,\Pi_0] = 0$, so $\delta^2 = \frac12[[\Pi_0,\Pi_0],-] = 0$, and the
Maurer-Cartan equation
\begin{equation} \label{MCOPEBRST}
    \delta\Sigma + \frac{1}{2}[\Sigma,\Sigma] = 0
\end{equation}
is equivalent to $[\Pi_0+\Sigma,\Pi_0+\Sigma] = 0$, i.e., by Proposition \ref{prop:BRST}(b), to the three
conditions
\begin{equation} \label{MCBRSTcomponents}
    (s_0+\sigma)^2 = 0, \qquad
    \text{(\ref{BRSTinv}) for } (s_0+\sigma,\ \mathcal{C}_0+\mathfrak{S}), \qquad
    \text{(\ref{OPEAss}) for } \mathcal{C}_0+\mathfrak{S}.
\end{equation}
Expanded in $\lambda$, these are precisely the perturbation conditions (6.6), (6.7) and (5.9) of
\cite{Hol}, which are there combined into the single equation $\delta_{\rm H}\beta_i = \alpha_i$
(eq.~(6.13) of \cite{Hol}) for $\beta_i = (s_i,\mathcal{C}_i,0,\dots)$, with
$\delta_{\rm H} = B_{\rm H} + b_{\rm H}$ built from his (5.5), (6.9) and Definition 6.2. Our differential
$\delta$ agrees with $\delta_{\rm H}$ up to signs: for homogeneous $f\in\Omega^n(V)$ of parity $\epsilon_f$
one finds $[\mathcal{C}_0,f] = (-1)^{n-1+\epsilon_f}\,b_{\rm H}f$ and $[s_0,f] = (-1)^{n-1}B_{\rm H}f$, so that
\begin{equation}
    \delta = \tau\,\delta_{\rm H}\,\tau^{-1}, \qquad
    \tau f := (-1)^{\frac{(n-1)(n-2)}{2} + (n+1)\epsilon_f} f ,
\end{equation}
and the cohomology of $\delta$ is isomorphic to the cohomology $\mathrm{H}^\bullet(\delta;V)$ of \cite{Hol}.
The operator $B$ preserves the arity while $b$ raises it, so the associativity condition
(the last condition in (\ref{MCBRSTcomponents})) is the same as (\ref{MCOPE}); the BRST data enter
only through the components in $\Omega^1(V)$ and $\Omega^2(V)$. The conditions of Definition
\ref{def:admissible} carry over verbatim to the graded setting.\\
Existence of the OPE in Euclidean Yang-Mills theory as a short-distance expansion to all orders
in perturbation theory, together with recursion relations for the OPE coefficients, the quantum
BRST differential and the antibracket, is proven in \cite{FH}.

\section{Further axioms} \label{sec:axioms}
So far the Maurer-Cartan equation encodes only associativity (\ref{OPEAss}) and, for gauge
theories, the BRST conditions. The other axioms C1)--C7) of \cite{Hol} also constrain a
perturbation $\mathcal{C}_0 + \mathfrak{S}$. The natural way to impose a constraint is to find a
subspace $L\subset\Omega^\bullet(V)$ of cochains satisfying its linearized form, such that
\begin{enumerate}
    \item[(i)] $L$ is closed under all compositions $\circ_i$, hence under the bracket;
    \item[(ii)] $\mathcal{C}_0\in L$ (and $s_0\in L$ in the gauge case), so that $b = [\mathcal{C}_0,-]$
    (respectively $\delta = [\Pi_0,-]$) maps $L$ to $L$.
\end{enumerate}
Then $L[1]$ is a sub-dg-Lie algebra, and its Maurer-Cartan elements are the perturbations that
preserve the constraint. Gauge transformations should then be generated by the degree-zero part of
$L$; indeed, the field redefinitions of \cite{Hol} (Definition 3.3) are required to commute with the
structures used below.

Constraints that say that $\mathcal{C}$ is invariant under a symmetry are of this type, by the
following elementary observation.

\begin{lemma} \label{lem:fixedpoints}
    Let $\{\Phi_\alpha\}$ be a family of maps $\Omega^\bullet(V)\to\Omega^\bullet(V)$, each additive,
    preserving arity and parity, and satisfying
    \begin{equation} \label{Phicomp}
        \Phi_\alpha(f\circ_i g) = \Phi_\alpha(f)\circ_i\Phi_\alpha(g)
    \end{equation}
    for all $f,g$ and $i$, and commuting with multiplication by real numbers. Then the common fixed
    points $L = \{f : \Phi_\alpha(f) = f \ \forall\alpha\}$ form a real subspace closed under all
    $\circ_i$ and under the bracket. If moreover $\mathcal{C}_0\in L$, then $b$ maps $L$ to $L$.
\end{lemma}
\begin{proof}
    $L$ is a real subspace because each $\Phi_\alpha$ is additive and commutes with real scalars. If
    $f,g\in L$ then $\Phi_\alpha(f\circ_i g) = f\circ_i g$ by (\ref{Phicomp}). The pre-Lie product and
    the bracket (\ref{bracketgraded}) are combinations of the $f\circ_i g$ with coefficients $\pm1$,
    and $\Phi_\alpha$ preserves arity and parity, which determine these signs; so $L$ is closed under
    the bracket. Finally $b f = [\mathcal{C}_0, f]$.
\end{proof}

We assume, as in \cite{Hol}, that the representation $R$ of $\mathrm{Spin}(D)$, the star operation
$\star$ and the grading $\gamma$ commute with one another and with the projections $\pi_\Delta$ of
(\ref{Vgrading}), and that $R$ is unitary for a choice of inner products on the finite-dimensional
spaces $V_\Delta$. We use the norms of these inner products in Definition \ref{def:admissible}.
In the gauge case we also assume that $s$ commutes with $R$ and $\star$ (\cite{Hol}, Section 6).

\subsection{C3) Bosonic nature}
Axiom C3) says that $\mathcal{C}$ is even under $\gamma$. This is already built into our setting:
$\mathfrak{S}$ is taken even and $\sigma$ odd in (\ref{MCOPEBRST}), and the bracket
(\ref{bracketgraded}) preserves parity.

\subsection{C2) Euclidean invariance}
Axiom C2) reads
\begin{equation} \label{C2}
    \mathcal{C}(g x_1 + a, \dots, g x_n + a) = R(g)^{-1}\,\mathcal{C}(x_1,\dots,x_n)\,R(g)^{\otimes n}
\end{equation}
for $g\in\mathrm{Spin}(D)$ (acting on $\mathbb{R}^D$ through $SO(D)$) and $a\in\mathbb{R}^D$, where we have
written $R^*(g)$ of \cite{Hol} as $R(g)^{-1}$. For $h = (g,a)$ and $f\in\Omega^n(V)$ define
\begin{equation} \label{Phih}
    (\Phi_h f)(x_1,\dots,x_n) := R(g)\, f(g x_1 + a,\dots, g x_n + a)\, \big(R(g)^{-1}\big)^{\otimes n}.
\end{equation}
Then (\ref{C2}) for $\mathcal{C}$ is the statement $\Phi_h\mathcal{C} = \mathcal{C}$ for all $h$.

\begin{proposition} \label{prop:C2}
    Each $\Phi_h$ maps $\Omega^n(V)$ to itself and satisfies (\ref{Phicomp}) whenever one side is
    defined. Consequently, if $\mathfrak{g}$ is admissible, its Euclidean invariant elements form a
    sub-dg-Lie algebra of $\mathfrak{g}[1]$.
\end{proposition}
\begin{proof}
    \emph{Domains.} The map $x\mapsto gx+a$ is an isometry of $\mathbb{R}^D$, so it preserves all distances
    $r_{ij}$ and hence maps $\mathcal{F}_n$ onto itself. Since it is affine, $\Phi_h f$ is again real
    analytic on $\mathcal{F}_n$. Since $R(g)$ commutes with $\gamma$, $\Phi_h$ preserves parity.

    \emph{Compositions.} Write $hx = gx+a$, $R = R(g)$, and let
    $(x_1,\dots,x_{p+q-1})\in\mathcal{F}_{p+q-1}$. Since $R$ commutes with each $\pi_\Delta$, the
    $\Delta$-th term of the series (\ref{compositionseries}) for $\Phi_h(f\circ_i g)$ is
    \begin{multline}
        R\, f\big(hx_1,..,hx_i, hx_{i+q},.., hx_{p+q-1}\,\big|\, R^{-1}v_1,..,R^{-1}v_i,\\
        \pi_\Delta\, g(hx_{i+1},..,hx_{i+q}\,|\,R^{-1}v_{i+1},..,R^{-1}v_{i+q}),\ \dots\big) = \\
        = (\Phi_h f)\big(x_1,..,x_i, x_{i+q},..\,\big|\, v_1,..,v_i,\\
        \pi_\Delta (\Phi_h g)(x_{i+1},..,x_{i+q}\,|\,v_{i+1},..,v_{i+q}),\ \dots\big),
    \end{multline}
    where we inserted $R^{-1}R = \mathrm{id}$ in front of the argument coming from $g$. This is the
    $\Delta$-th term of the series for $(\Phi_h f)\circ_i(\Phi_h g)$. In the graded case of
    (\ref{compositiongraded}), the Koszul sign is the same on both sides since $R$ commutes with
    $\gamma$. Because $R$ preserves each $V_\Delta$ and is unitary there, corresponding partial sums are mapped to
    one another and corresponding terms have equal norms, so each convergence condition of Definition
    \ref{def:admissible} holds for one side if and only if it holds for the other (the isometry maps
    connected components of $\mathcal{F}_n$ to connected components). Hence (\ref{Phicomp}) holds, $f,g$
    are composable if and only if $\Phi_h f,\Phi_h g$ are, and Lemma \ref{lem:fixedpoints}, applied
    inside $\mathfrak{g}$, gives the claim, since $\mathcal{C}_0$ (and $s_0$) are invariant.
\end{proof}

For the invariant cochains, translation invariance means that $f(x_1,\dots,x_n)$ depends only on the
differences $x_i - x_j$, as in Definition 6.2 of \cite{Hol}. The degree-zero invariant elements
$\psi\in\Omega^1(V)$ are the constant maps commuting with $R$, matching the requirement
$zR(g) = R(g)z$ on field redefinitions in \cite{Hol}.

\subsection{C1) Hermitian conjugation}
Axiom C1) reads $\mathcal{C}(x_1,\dots,x_n) = \star\,\mathcal{C}(x_1,\dots,x_n)\,\star^{\otimes n}$, where
$\star$ is antilinear and involutive and $\star^{\otimes n}$ is its $n$-fold tensor product. For
$f\in\Omega^n(V)$ define
\begin{equation}
    f^\star(x_1,\dots,x_n) := \star\, f(x_1,\dots,x_n)\, \star^{\otimes n}.
\end{equation}
This is again complex linear in its arguments, and $(cf)^\star = \bar c f^\star$ for $c\in\mathbb{C}$.

\begin{proposition} \label{prop:C1}
    The map $f\mapsto f^\star$ is an antilinear involution of $\Omega^\bullet(V)$ satisfying
    $(f\circ_i g)^\star = f^\star\circ_i g^\star$ whenever one side is defined. Consequently, if
    $\mathfrak{g}$ is admissible and $\mathfrak{g}^\star = \mathfrak{g}$, its Hermitian elements
    $\mathfrak{g}_{\mathbb{R}} := \{f\in\mathfrak{g} : f^\star = f\}$ form a real sub-dg-Lie algebra, and
    \begin{equation}
        \mathfrak{g} = \mathfrak{g}_{\mathbb{R}}\oplus \mathrm{i}\,\mathfrak{g}_{\mathbb{R}},
    \end{equation}
    i.e.\ $\mathfrak{g}[1]$ is the complexification of the real dg-Lie algebra
    $\mathfrak{g}_{\mathbb{R}}[1]$.
\end{proposition}
\begin{proof}
    Involutivity follows from $\star^2 = \mathrm{id}$, and $\star$ preserves parity since it commutes with
    $\gamma$. For compositions, the points are untouched and, using $\star^2 = \mathrm{id}$ in front of
    the argument coming from $g$, the $\Delta$-th term of $(f\circ_i g)^\star$ is
    \begin{multline}
        \star f\big(\dots\,|\,\star v_1,..,\star v_i,\ \pi_\Delta\, g(\dots|\star v_{i+1},..),\ \dots\big) = \\
        = f^\star\big(\dots\,|\, v_1,..,v_i,\ \pi_\Delta\, g^\star(\dots| v_{i+1},..),\ \dots\big),
    \end{multline}
    where we used that $\star$ commutes with $\pi_\Delta$. The Koszul sign in
    (\ref{compositiongraded}) is a real number, so it is unchanged by $\star$, and the parities
    $|\star v| = |v|$ agree. Since $\star$ is a continuous real-linear map on each finite-dimensional
    $V_\Delta$, it commutes with the partial sums over $\Delta$ and preserves norms up to a constant, so each
    convergence condition of Definition \ref{def:admissible} holds for a series if and only if it holds
    for its image. So $(f\circ_i g)^\star = f^\star\circ_i g^\star$, and Lemma
    \ref{lem:fixedpoints} applies to the family consisting of the single map $f\mapsto f^\star$, with
    $\mathcal{C}_0$ (and $s_0$) Hermitian. The decomposition is
    $f = \frac12(f+f^\star) + \mathrm{i}\,\frac{1}{2\mathrm{i}}(f - f^\star)$, with both parenthesized terms Hermitian.
\end{proof}

Thus Hermitian perturbations are the Maurer-Cartan elements of the real form, with a real
deformation parameter $\lambda$. Combining Propositions \ref{prop:C2} and \ref{prop:C1}, the elements of $\mathfrak{g}$
that are both Euclidean invariant and Hermitian form a real sub-dg-Lie algebra (the intersection of
two sub-dg-Lie algebras), and perturbations preserving C1), C2) and C3) are precisely its
Maurer-Cartan elements.

\subsection{C5) Factorization}
By the coherence theorem of \cite{Hol} (Theorem 4.1 and Proposition 4.1 there), the higher
coefficients $\mathcal{C}(x_1,\dots,x_n)$ are determined by the two-point coefficients, and the
factorization conditions reduce to (\ref{OPEAss}) together with the symmetry and normalization
conditions (eqs.~(4.6), (4.7) of \cite{Hol}). Granting the convergence assumptions of that theorem, no
further condition arises beyond those discussed here.

\subsection{C6) Scaling} \label{sec:C6}
Axiom C6) of \cite{Hol} (axiom C5) in \cite{HH}) bounds the scaling degree of each component.
Recall that the scaling degree of a function $u$ on $\mathcal{F}_n$ is
$\mathrm{sd}\,u = \inf\{\alpha\in\mathbb{R} : \lim_{\rho\to0}\rho^{\alpha}u(\rho X) = 0 \text{ for all } X\}$,
where $\rho X = (\rho x_1,\dots,\rho x_n)$; note that $\mathcal{F}_n$ is invariant under such rescalings.
For $v_k\in V_{\Delta_k}$ and the projection onto $V_{\Delta'}$, the axiom requires
\begin{equation} \label{C6bound}
    \mathrm{sd}\,\pi_{\Delta'}f(x_1,\dots,x_n)(v_1,\dots,v_n) \le \Delta_1+\dots+\Delta_n-\Delta' .
\end{equation}
Since $\mathrm{sd}(u+v)\le\max(\mathrm{sd}\,u,\mathrm{sd}\,v)$, the cochains obeying (\ref{C6bound}) form a
linear subspace $\Omega^\bullet_{\rm sd}(V)$, and $\mathcal{C}_0\in\Omega^2_{\rm sd}(V)$. Each term of the
series (\ref{compositionseries}) obeys the bound expected for $f\circ_i g$: all points are scaled
together, the scaling degrees of the two factors add, and the bounds for $f$ and $g$ add up to
\begin{equation}
    \big(\textstyle\sum_{k\in f}\Delta_k + \Delta - \Delta'\big) + \big(\textstyle\sum_{k\in g}\Delta_k - \Delta\big)
    = \textstyle\sum_{k}\Delta_k - \Delta',
\end{equation}
where $\Delta$, the dimension of the intermediate field, cancels. Hence every finite partial sum of
(\ref{compositionseries}) obeys the bound as well.

This does not extend to the infinite sum, because the limit $\rho\to0$ need not commute with the sum
over $\Delta$. For instance, each function $e^{-k\rho}$, $k\ge1$, has scaling degree $0$, while
$\sum_{k\ge1}e^{-k\rho} = (e^{\rho}-1)^{-1}$ has scaling degree $1$: as $\rho\to0$, more and more terms
contribute. The convergence required in Definition \ref{def:admissible} does not exclude this, since a
ray $\{\rho X : 0<\rho\le1\}$ is not contained in any compact subset of $\mathcal{F}_n$; the series above
converges uniformly on every compact subset of $(0,\infty)$. We therefore add a condition on the
behaviour of the remainder along such rays.

\begin{definition} \label{def:scaleadmissible}
    Let $f\in\Omega^p(V)$ and $g\in\Omega^q(V)$ be composable at $i$, and let $S_N$ denote the partial sum
    of (\ref{compositionseries}) over the intermediate dimensions $\Delta\le N$. For $v_k\in V_{\Delta_k}$
    and $\Delta'\in I$ put $d := \sum_k\Delta_k - \Delta'$. We say that $f$ and $g$ are
    \emph{scale-uniformly composable at $i$} if for all such $v_k$, $\Delta'$, every compact
    $K\subset\mathcal{F}_{p+q-1}$ and every $\delta>0$ there is an $N$ with
    \begin{equation} \label{scaleuniform}
        \sup_{X\in K,\ 0<\rho\le1}\ \rho^{d+\delta}\,
        \Big\|\pi_{\Delta'}\big((f\circ_i g) - S_N\big)(\rho X)(v_1,\dots,v_{p+q-1})\Big\| < \infty .
    \end{equation}
    An admissible subspace $\mathfrak{g}$ is \emph{scale-admissible} if any $f,g\in\mathfrak{g}$ are
    scale-uniformly composable at every $i$.
\end{definition}

Condition (\ref{scaleuniform}) only involves $\rho\le1$, i.e.\ short distances, and it excludes the
example above (with $d=0$, the weighted remainder grows like $\rho^{\delta-1}$). It is a condition in
addition to Definition \ref{def:admissible}, which is still needed for the dg-Lie algebra structure.

\begin{proposition} \label{prop:C6}
    Let $\mathfrak{g}$ be scale-admissible, and put $\mathfrak{g}_{\rm sd} := \mathfrak{g}\cap\Omega^\bullet_{\rm sd}(V)$.
    Then $f\circ_i g\in\mathfrak{g}_{\rm sd}$ for all $f,g\in\mathfrak{g}_{\rm sd}$ and all $i$. Consequently, if
    $\mathcal{C}_0\in\mathfrak{g}_{\rm sd}$, then $\mathfrak{g}_{\rm sd}[1]$ is a sub-dg-Lie algebra of $\mathfrak{g}[1]$,
    whose Maurer-Cartan elements are the perturbations preserving C6).
\end{proposition}
\begin{proof}
    Fix the inputs $v_k$, the output label $\Delta'$, a configuration $X$ and $\delta>0$. Applying
    (\ref{scaleuniform}) with $K = \{X\}$ and $\delta/2$, there are $N$ and $c<\infty$ with
    $\rho^{d+\delta/2}\|\pi_{\Delta'}(f\circ_i g - S_N)(\rho X)\|\le c$ for $0<\rho\le1$. Then
    \begin{equation}
        \rho^{d+\delta}\|\pi_{\Delta'}(f\circ_i g)(\rho X)\|
        \le \rho^{d+\delta}\|\pi_{\Delta'}S_N(\rho X)\| + c\,\rho^{\delta/2} .
    \end{equation}
    The first term tends to $0$ as $\rho\to0$ because $S_N$ is a finite sum of terms obeying
    (\ref{C6bound}), and so does the second. Hence $f\circ_i g$ obeys (\ref{C6bound}); it lies in
    $\mathfrak{g}$ by admissibility. The bracket and $b = [\mathcal{C}_0,-]$ are built from the
    compositions, so the last statement follows as in Lemma \ref{lem:fixedpoints}.
\end{proof}

\begin{rem} \label{rem:homogeneous}
    \emph{Homogeneous cochains.} Suppose that $f$ and $g$ are homogeneous, i.e.\
    $\pi_{\Delta'}f(\rho X)(v_1,\dots) = \rho^{-(\sum_k\Delta_k-\Delta')}\,\pi_{\Delta'}f(X)(v_1,\dots)$
    for homogeneous inputs, and similarly for $g$, as for the free massless field or in a
    conformal field theory. Then each term of (\ref{compositionseries}) is homogeneous of degree $-d$,
    independently of $\Delta$, so $\rho^d\,(f\circ_i g - S_N)(\rho X) = (f\circ_i g - S_N)(X)$, and
    (\ref{scaleuniform}) follows from the uniform convergence on compact sets in Definition
    \ref{def:admissible}, even with $\delta = 0$.
\end{rem}

\begin{rem} \label{rem:HH}
    \emph{Perturbative $\varphi^4_4$-theory.} The closest available results are those of
    \cite{HH}. Theorem~1 there bounds, at each perturbation order and in the massive theory, the
    remainder of the factorisation
    \begin{equation}
        \mathcal{C}(x_1,\dots,x_N) = \mathcal{C}(x_M,\dots,x_N)\big(\mathcal{C}(x_1,\dots,x_M)\otimes\mathrm{id}\big),
    \end{equation}
    which is a composition $f\circ_0 g$ in our notation, summed over intermediate dimensions $\le D$, on
    the domain where $\xi := \max_{i\le M}|x_i-x_M|/\min_{j>M}|x_j-x_M| < 1$ (the analogue of
    Lemma \ref{lem:domains}(c)). The bound is a factor depending only on $\xi$ and $D$, which tends to
    zero as $D\to\infty$, times
    \begin{equation}
        \frac{\max_i\big(1/m,\,|x_i-x_N|\big)^{[B]+1}}{\min_{i<j}|x_i-x_j|^{\sum_j[A_j]+1}} .
    \end{equation}
    where $[A_1],...,[A_N]$ are dimensions of the inputs, and $[B]$ - is a dimension of the output. Since $\xi$ is invariant under rescaling, this gives (\ref{scaleuniform}) for these compositions, but with the exponent
    $\sum_j[A_j]+1$ in place of $d = \sum_j[A_j]-[B]$. The massless case is treated in Theorem~3 of
    \cite{HH}, with $1/m$ replaced by a length scale $L$. Separately, Corollary~1 of \cite{HH} states that
    the perturbative OPE coefficients satisfy the scaling axiom at each order, as a consequence of the
    bounds of \cite{HHrec}. Whether the sharp form of (\ref{scaleuniform}) holds for the compositions of
    perturbative coefficients, and hence whether they generate a scale-admissible subspace, is left
    open here. Convergence of the operator product expansion inside correlation functions, with
    remainder of order $|x|^{\Delta}$ at short distances, is proven in \cite{HK} and \cite{HHK}.
\end{rem}

\subsection{C4) Identity element and C7) symmetry}
These two axioms are of a different nature: they involve the unit $1\in V$ and the Taylor expansion
map $t(x_1,x_2)$, i.e.\ structure built from $\mathcal{C}_0$ itself, and cannot be imposed by Lemma
\ref{lem:fixedpoints}.

For C4), the analogue in ordinary Hochschild theory is the normalized subcomplex of cochains that
vanish whenever one argument is the unit. Assuming that $t$ is not deformed, a perturbation preserving
C4) satisfies $\mathfrak{S}(x_1,x_2)(1\otimes v) = 0 = \mathfrak{S}(x_1,x_2)(v\otimes 1)$, so the
candidate subspace consists of cochains $f$ with $f(\dots,1,\dots) = 0$. These are closed under
compositions, since a unit argument is always an argument of either $f$ or $g$. However, the unit of
$\mathcal{C}_0$ is only one-sided: $\mathcal{C}_0(x_1,x_2)(1\otimes v) = v$, but
$\mathcal{C}_0(x_1,x_2)(v\otimes1) = t(x_1,x_2)v$. Evaluating $bf$ on $(v_1,\dots,v_{n+1})$ with
$v_k = 1$, the terms that cancel pairwise in the algebraic case now cancel only if $f$ is
\emph{$t$-covariant}: for $1<k\le n$,
\begin{equation} \label{tcov}
    f(\dots,x_{k-1},\widehat{x_k},\dots)\big(\dots, v, \dots\big)
    = f(\dots,\widehat{x_{k-1}},x_k,\dots)\big(\dots, t(x_{k-1},x_k)\,v, \dots\big),
\end{equation}
with $v$ in the $(k-1)$-st slot, together with an analogous condition involving $t$ for the last
slot. This is the cochain version of eq.~(4.7) of \cite{Hol}. When $t(x,y) = e^{(x-y)\cdot\partial}$
is generated by derivations $\partial_\mu$ of $V$, as suggested by eq.~(3.7) and Section 10 of
\cite{Hol}, (\ref{tcov}) becomes a compatibility of $f$ with the $\partial_\mu$. Whether normalized $t$-covariant cochains are closed under
the compositions, given that the output of $g$ is placed at its own reference point $x_{i+q}$,
requires a separate argument which we do not attempt here.

Axiom C7) intertwines permutations of the points with a change of the reference point through $t$. In
ordinary algebra, deformations that keep commutativity are controlled by Harrison rather than
Hochschild cohomology, which already requires a different construction \cite{Harrison}. Here the permutations are
coupled to $t$, so that the relevant structure is closer to a vertex algebra than to an associative
algebra; compare the vertex-operator formulation of \cite{HO}. The deformation theory of vertex
algebras has been formulated operadically in \cite{BSHK}, \cite{SKH}, following \cite{T}, where the
symmetric group action and translation covariance are built into the operad. We expect that
incorporating C4) and C7) amounts to identifying the dg-Lie algebra of this paper with the
associative part of such a deformation complex for the OPE, and we leave this to future work.

\section{Discussion and future outlook}
\subsection{Speculations about the BV Laplacian}
It is well known (see for example \cite{Trader}, \cite{Menichi} and \cite{LJZ}) that if the associative unital algebra $A$ has a non-degenerate trace:
\begin{equation}
    \text{tr}: A \rightarrow k
\end{equation}
\begin{equation}
    \text{tr}(a \cdot b) = \text{tr}(b \cdot a)
\end{equation}
for $a,b \in A$, then its Hochschild complex $C^\bullet(A,A)$ is equipped with a BV Laplacian, which is dual to the Connes' boundary operator. Here is how to define it. First of all consider the Hochschild chain complex $C_\bullet(A)$:
\begin{equation}
    C_n(A) = A^{\otimes (n+1)}
\end{equation}
We can use the pairing induced by the trace on $A$:
\begin{gather}
    \langle f, c \rangle = \text{tr}[f(a_1 ,..., a_n) \cdot a_{n+1}]\\
    \text{for} \,\,f \in C^{n}(A,A), \, c = a_1 \otimes a_2 \otimes...\otimes a_{n+1} \in C_n(A)
\end{gather}
to identify chains with cochains. The BV Laplacian is then a map:
\begin{equation}
    \Delta: C^n(A,A) \rightarrow C^{n-1}(A,A)
\end{equation}
given by
\begin{equation}
    \langle \Delta f,a_1 \otimes...\otimes a_n \rangle = \sum_{i = 1}^n (-1)^{i(n-1)} \text{tr} \, f(a_i,...,a_{n-1},a_n,a_1,...,a_{i-1})
\end{equation}
$\Delta$ squares to zero on $HH^\bullet(A,A)$, anticommutes with the standard Hochschild differential, and satisfies the BV-algebra relation (up to some redefinition of the bracket):
\begin{equation}
    [f,g] = (-1)^{(n-1)m +1}\big( \Delta (f \cup g) - \Delta f \cup g - (-1)^n f \cup \Delta g \big)
\end{equation}
for the standard cup-product:
\begin{equation}
    f\cup g \, (a_1,...,a_{n+m}) =f(a_1,...,a_n) \cdot g(a_{n+1},..., a_{n+m})
\end{equation}
for $f \in HH^n(A,A)$, $g \in HH^m(A,A)$.\\
We can then raise a question: can we find an analogous BV Laplacian operator for the position-dependent Hochschild complex $\Omega^\bullet(V)$, which would allow us to promote the equation (\ref{MCOPE}) to an analog of (\ref{QMEpertrubative})? And what the physical meaning of such an equation would be, if the equation (\ref{MCOPE}) is already dealing with the quantum field theory, so how can we quantize it again? Of course, as the only trace we can expect to have on $V$ comes from the trace of the QFT Hilbert space $\mathcal{H}$:
\begin{equation}
    \mathcal{O}_a \rightarrow \text{tr}_\mathcal{H} \,\mathcal{O}_a(0)
\end{equation}
and comparing to the usual thermal expectation value:
\begin{equation}
  \langle \mathcal{O}_a  \rangle_T = \frac{\text{tr}_\mathcal{H} \,\mathcal{O}_a(0)  \,e^{-\frac{H}{T}}}{\text{tr}_\mathcal{H}   \,e^{-\frac{H}{T}}}
\end{equation}
it looks like it would be related either to the topological theory with the Hamiltonian $H = 0$, or to the infinite temperature limit $T \rightarrow \infty$.\\
Notice that the potential BV-equation will mix  terms of different arity which complicates it interpretation in terms of the usual QFT. It is something rather bizarre.

\subsection{Deformation of the VOA}
In light of the paper \cite{HO}, which describes the OPE coefficients with the help of a certain Vertex Operator Algebra, it would be interesting to investigate whether the Maurer-Cartan equation obtained here can be related to the deformation theory of the VOAs, see for example \cite{SKH}, \cite{BSHK}, \cite{T}, \cite{Huang}, \cite{N}, \cite{SiLi}.

\subsection{Relation to the perturbation theory around the Gaussian fixed point}
Of course, it would also be curious to see, whether the equation (\ref{MCOPE}) will reduce to the standard QFT perturbation theory description around the Gaussian fixed point in full generality. Some examples were considered in \cite{HO}.

\section*{Acknowledgments}
The author is grateful to Liam Fox and Mikhail Kapranov for fruitful discussions. \\
Before submitting the paper to arXiv I decided to ask Claude to check it, and he pointed out that additional lemma is required to make sure that introduced compositions are well defined. I put his proof in the appendix D. And everything else in the text regarding "convergence" and "admissibility" is due to him as well. I was not originally planning to explore these questions at all. On the gauge theory question my paper initially only contained a vague comment hinting towards possible future research direction. But Claude interpreted it as a mistake and replaced it with an entire new subsection (which I kept), where he employed the Koszul sign rule and adjusted the prove of the Jacobi identity for this generalized case. I placed his proof in Appendix C. He also pointed out that the paper would not be complete without any mention of other axioms $C1 - C7$, so he also wrote section 4. After all of that I gave the new draft to my friend with access to a more expensive ChatGPT model. And this model pointed out that Claude's original convergence condition was too restrictive, because it excluded even the free field theory. So, I replaced it with ChatGPT's version.
I checked all the AI proofs, and I think they are correct.

\begin{appendices}
\section{Proof of the Jacobi identity} \label{AppA}
The proof is almost identical to the one, given in \cite{Gersten}. We will reproduce it here, adjusted for our purposes.
\begin{lemma}
    It is enough to prove that the pre-Lie product satisfies the graded associator identity
\begin{equation} \label{Ass}
    (f \circ g) \circ h - f \circ (g \circ h) = (-1)^{(q-1)(r-1)}\big[(f \circ h) \circ g - f \circ (h \circ g) \big]
\end{equation}

\end{lemma}
\begin{proof}
    Indeed, the first term in the Jacobi identity has the form:
%\begin{equation}
%    (-1)^{(p-1)(r-1)}\big[(f \circ g - (-1)^{(p-1)(q-1) }g \circ f) \circ h - (-1)^{(p+q-2)(r-1)}  h \circ (f \circ g - (-1)^{(p-1)(q-1) }g \circ f) \big]
%\end{equation}
\begin{equation}
    (-1)^{p' r'}\big[(f \circ g - (-1)^{p' q' }g \circ f) \circ h - (-1)^{(p'+q')r'}  h \circ (f \circ g - (-1)^{p'q'}g \circ f) \big]
\end{equation}
Rewriting the second term using the identity (\ref{Ass}) for the triple $h,f,g$ one gets:
\begin{equation}
    (-1)^{p' r'}\big[(f \circ g - (-1)^{p' q' }g \circ f) \circ h - (-1)^{(p'+q')r'}  \big((h\circ f) \circ g - (-1)^{p'q'} (h \circ g) \circ f \big) \big]
\end{equation}
Applying the same procedure to other terms in the LHS of the Jacobi identity, it becomes:
\begin{multline}
    (-1)^{p' r'}\big[(f \circ g - (-1)^{p' q' }g \circ f) \circ h - (-1)^{(p'+q')r'}  \big((h\circ f) \circ g - (-1)^{p'q'} (h \circ g) \circ f \big) \big]+\\
(-1)^{p' q'}\big[(g \circ h - (-1)^{q' r' }h \circ g) \circ f - (-1)^{(q'+r')p'}  \big((f\circ g) \circ h - (-1)^{q'r'} (f \circ h) \circ g \big) \big]+\\
(-1)^{q' r'}\big[(h \circ f - (-1)^{p' r' }f \circ h) \circ g - (-1)^{(r'+p')q'}  \big((g\circ h) \circ f - (-1)^{p'r'} (g \circ f) \circ h \big) \big]
\end{multline}
which vanish identically.
\end{proof}
In order to prove the graded associator identity, we will need a couple of technical lemmas.
\begin{lemma} \label{techLemma}
\begin{equation}
    ( f \circ_i g) \circ_j h = \begin{cases}
        ( f \circ_j h) \circ_{i+r-1} g, \quad 0 \leq j \leq i-1\\
         f \circ_i ( g \circ_{j-i} h), \quad i \leq j \leq i+q-1\\
         ( f \circ_{j-q+1} h) \circ_i g, \quad i+q \leq j \leq p+q-2
    \end{cases}
\end{equation}
\end{lemma}
This lemma is proven by a direct computation, which we give in  \hyperref[sec: Appendix B]{Appendix B}.
\begin{lemma}
    \begin{equation} \label{primedsum}
        (f \circ g) \circ h - f \circ (g \circ h) = \sum_{ij}{}^{'} (-1)^{i(q-1) + j(r-1)} ( f \circ_i g) \circ_j h
    \end{equation}
\end{lemma}
Where the sum $\sum'$ runs over $i,j$ such that either $0 \leq j \leq i-1$ or $i+q \leq j \leq p+q-2$.
\begin{proof}
    The proof follows from the calculation:
\begin{multline}
    f \circ (g \circ h) = \sum_{\lambda =0}^{p-1}\sum_{\mu=0}^{q-1} (-1)^{(r-1)\mu + (q+r-2) \lambda} f \circ_{\lambda} (g \circ_\mu h) =\\ = \sum_{i =0}^{p-1}\sum_{j=i}^{q-1+i} (-1)^{(r-1)j + (q-1) i} f \circ_{i} (g \circ_{j-i} h)
\end{multline}
and the second line in the lemma (\ref{techLemma}).
\end{proof}
\begin{lemma}
    The identity (\ref{Ass}) holds.
\end{lemma}
\begin{proof}
    The proof follows from (\ref{primedsum}) used for the triples $f,g,h$ and $f,h,g$; and two calculations:
\begin{multline}
    \sum_{i=0}^{p-1}\sum_{j=0}^{i-1} (-1)^{i(q-1)+j(r-1)} ( f \circ_i g) \circ_j h = \sum_{i=0}^{p-1}\sum_{j=0}^{i-1} (-1)^{i(q-1)+j(r-1)} ( f \circ_j h) \circ_{i+r-1} g = \\=
   \sum_{j=0}^{p-2}\sum_{i=j+1}^{p-1} (-1)^{i(q-1)+j(r-1)} ( f \circ_j h) \circ_{i+r-1} g = \\=(-1)^{(q-1)(r-1)} \sum_{\lambda = 0}^{p-2} \sum_{\mu = \lambda +r}^{p+r-2} (-1)^{\mu(q-1) + \lambda(r-1)} ( f \circ_\lambda h) \circ_\mu g
\end{multline}
and:
\begin{multline}
 \sum_{i=0}^{p-1}\sum_{j=i+q}^{p+q-2} (-1)^{i(q-1)+j(r-1)} ( f \circ_i g) \circ_j h = \\ =\sum_{i=0}^{p-1}\sum_{j=i+q}^{p+q-2} (-1)^{i(q-1)+j(r-1)} ( f \circ_{j-q+1} h) \circ_{i} g = \\= 
 \sum_{j=q}^{p+q-2}\sum_{i=0}^{j-q} (-1)^{i(q-1)+j(r-1)} ( f \circ_{j-q+1} h) \circ_{i} g = \\ = (-1)^{(q-1)(r-1)}
 \sum_{\lambda = 1}^{p-1} \sum_{\mu = 0}^{\lambda-1} (-1)^{\mu(q-1) + \lambda(r-1)} ( f \circ_{\lambda} h) \circ_{\mu} g 
\end{multline}
\end{proof}

\section{Proof of the technical lemma}\label{sec: Appendix B}
Let's evaluate $( f \circ_i g) \circ_j h$ on the arbitrary collection of $p+q+r-2$ points $x_1,...,x_{p+q+r-2}$ of $M$ and $p+q+r-2$ vectors $v_1,...,v_{p+q+r-2}$ in $V$. For $0 \leq j \leq i-1$ we get:
\begin{multline}
\big(( f \circ_i g) \circ_j h \big) (x_1,...,x_{p+q+r-2} | v_1,...,v_{p+q+r-2}) = \\ =
f(x_1,...,x_j,x_{j+r},...,x_{i+r-1}, x_{i +q +r-1},...,x_{p+q+r-2}|v_1,...,v_j, h_{(j,r)},\\ v_{j+r+1},..., v_{i+r-1},
g_{(i+r-1,q)}, v_{i+q+r},...,v_{p+q+r-2})
\end{multline}
where we used the notations:
\begin{equation}
    h_{(j,r)} = h(x_{j+1},...,x_{j+r}| v_{j+1},...,v_{j+r})
\end{equation}
Note that, strictly speaking, as written, the formula does not hold for $j =i-1$. The proper way to understand it in this case is that there are no arguments left in $f$ between $h$ and $g$, so the expression will look just as follows: $f(...,h_{(i-1,r)}, g_{(i+r-1,q)},...)$. \\
We see that the result indeed agrees with:
\begin{equation}
    \big( ( f \circ_j h)  \circ_{i+r-1} g \big) (x_1,...,x_{p+q+r-2} | v_1,...,v_{p+q+r-2})
\end{equation}
For $i \leq j \leq i+q-1$ we have:
\begin{multline}
\big(( f \circ_i g) \circ_j h \big) (x_1,...,x_{p+q+r-2} | v_1,...,v_{p+q+r-2}) = \\ =
f(x_1,...,x_i, x_{i+q+r-1},...,x_{p+q+r-2}| v_1,...,v_i, g(x_{i+1},...,x_{j}, x_{j+r},\\...,x_{i+q+r-1}|v_{i+1},...v_j, h_{(j,r)}, v_{j+r+1},...,v_{i+q+r-1}), v_{i+q+r},..., v_{p+q+r-2})
\end{multline}
which agrees with:
\begin{equation}
    \big( f \circ_i ( g \circ_{j-i} h) \big) (x_1,...,x_{p+q+r-2} | v_1,...,v_{p+q+r-2})
\end{equation}
Finally, for $\quad i+q \leq j \leq p+q-2$ we have:
\begin{multline}
    \big(( f \circ_i g) \circ_j h \big) (x_1,...,x_{p+q+r-2} | v_1,...,v_{p+q+r-2}) = \\ =  
    f(x_1,..,x_i, x_{i+q},...,x_j, x_{j+r},...,x_{p+q+r-2}| \\ v_1,...,v_i, g_{(iq)},v_{i+q+1},...v_j, h_{(jr)}, v_{j+r+1},...,v_{p+q+r-2})
\end{multline}
which is equal to:
\begin{equation}
\big(( f \circ_{j-q+1} h) \circ_i g \big) (x_1,...,x_{p+q+r-2} | v_1,...,v_{p+q+r-2})
\end{equation}

\section{The graded Jacobi identity}\label{AppC}

We prove Proposition \ref{prop:BRST}(a). Throughout, $f\in\Omega^p(V)$, $g\in\Omega^q(V)$,
$h\in\Omega^r(V)$ are homogeneous of parities $\epsilon_f,\epsilon_g,\epsilon_h$, $\circ_i$ is the
composition (\ref{compositiongraded}) with its Koszul sign, and $\circ$, $[-,-]$ are as in
(\ref{bracketgraded}). Graded antisymmetry of the bracket is immediate from its definition. For
vectors $v_1,v_2,\dots$ we write $A(m) := |v_1|+\dots+|v_m|$; all signs are taken mod 2.

\begin{lemma} \label{lem:techgraded}
    With the Koszul signs, Lemma \ref{techLemma} becomes
    \begin{equation}
        ( f \circ_i g) \circ_j h = \begin{cases}
            (-1)^{\epsilon_g\epsilon_h}( f \circ_j h) \circ_{i+r-1} g, \quad 0 \leq j \leq i-1,\\
             f \circ_i ( g \circ_{j-i} h), \quad i \leq j \leq i+q-1,\\
            (-1)^{\epsilon_g\epsilon_h}( f \circ_{j-q+1} h) \circ_i g, \quad i+q \leq j \leq p+q-2.
        \end{cases}
    \end{equation}
\end{lemma}
\begin{proof}
    Without the signs, the two sides of each case are equal by Lemma \ref{techLemma}, proven in
    Appendix B. It remains to compare the Koszul signs, evaluating both sides on the vectors
    $v_1,\dots,v_{p+q+r-2}$. Recall that the
    output of $g$ applied to $v_{k+1},\dots,v_{k+q}$ has parity
    $\epsilon_g + A(k+q) - A(k)$, and similarly for $h$.

    \emph{Case $j\le i-1$.} On the left, the outer $\circ_j h$ gives $\epsilon_h A(j)$. The inner
    $\circ_i g$ is evaluated on the list $(v_1,\dots,v_j,h(\dots),v_{j+r+1},\dots)$, whose first $i$
    entries have total parity $A(j) + \epsilon_h + A(j+r) - A(j) + A(i+r-1) - A(j+r) = A(i+r-1) + \epsilon_h$,
    giving $\epsilon_g(A(i+r-1) + \epsilon_h)$. On the right, the outer $\circ_{i+r-1} g$ gives
    $\epsilon_g A(i+r-1)$, and the inner $\circ_j h$ is evaluated on a list whose first $j$ entries are
    $v_1,\dots,v_j$ (since $j < i+r-1$), giving $\epsilon_h A(j)$. The difference is $\epsilon_g\epsilon_h$.

    \emph{Case $i\le j\le i+q-1$.} On the left: $\epsilon_h A(j)$ from the outer composition and
    $\epsilon_g A(i)$ from the inner one, since $h$ is inserted after the first $i$ entries. On the
    right: $(\epsilon_g+\epsilon_h)A(i)$ from the outer composition with $g\circ_{j-i}h$, and
    $\epsilon_h(A(j) - A(i))$ from the inner one. The totals agree.

    \emph{Case $j\ge i+q$.} On the left: $\epsilon_h A(j) + \epsilon_g A(i)$. On the right, the outer
    $\circ_i g$ gives $\epsilon_g A(i)$; the inner $\circ_{j-q+1} h$ is evaluated on
    $(v_1,\dots,v_i,g(\dots),v_{i+q+1},\dots)$, whose first $j-q+1$ entries have parity
    $A(i) + \epsilon_g + A(i+q) - A(i) + A(j) - A(i+q) = A(j) + \epsilon_g$, giving
    $\epsilon_h(A(j)+\epsilon_g)$. The difference is $\epsilon_g\epsilon_h$.
\end{proof}

\begin{lemma} \label{lem:primedgraded}
    Let $P(f,g,h) := (-1)^{(q+r)\epsilon_f + (r-1)\epsilon_g}$. Then
    \begin{equation} \label{primedsumgraded}
        (f \circ g) \circ h - f \circ (g \circ h) = P(f,g,h)\sum_{ij}{}^{'} (-1)^{i(q-1) + j(r-1)} ( f \circ_i g) \circ_j h,
    \end{equation}
    with $\sum'$ as in (\ref{primedsum}).
\end{lemma}
\begin{proof}
    Since $f\circ g$ has arity $p+q-1$ and parity $\epsilon_f+\epsilon_g$, (\ref{bracketgraded}) gives
    \begin{equation}
        (f\circ g)\circ h = \sum_{i=0}^{p-1}\sum_{j=0}^{p+q-2}
        (-1)^{(r-1)(\epsilon_f+\epsilon_g) + (q-1)\epsilon_f + i(q-1) + j(r-1)} (f\circ_i g)\circ_j h ,
    \end{equation}
    and the exponent equals $(q+r)\epsilon_f + (r-1)\epsilon_g + i(q-1) + j(r-1)$. Since $g\circ h$ has
    arity $q+r-1$ and parity $\epsilon_g+\epsilon_h$,
    \begin{equation}
        f\circ(g\circ h) = \sum_{\lambda=0}^{p-1}\sum_{\mu=0}^{q-1}
        (-1)^{(q+r-2)(\epsilon_f+\lambda) + (r-1)\epsilon_g + \mu(r-1)} f\circ_\lambda(g\circ_\mu h).
    \end{equation}
    With $i = \lambda$, $j = \lambda+\mu$, the exponent becomes
    $(q+r)\epsilon_f + (r-1)\epsilon_g + i(q-1) + j(r-1)$, the same as before. By the middle case of
    Lemma \ref{lem:techgraded}, $f\circ_i(g\circ_{j-i}h) = (f\circ_i g)\circ_j h$ for
    $i\le j\le i+q-1$, so these terms cancel against the corresponding terms of $(f\circ g)\circ h$,
    and the remaining ones are (\ref{primedsumgraded}).
\end{proof}

\begin{lemma}
    The graded associator identity holds:
    \begin{equation} \label{Assgraded}
        (f \circ g) \circ h - f \circ (g \circ h) = (-1)^{|g||h|}\big[(f \circ h) \circ g - f \circ (h \circ g) \big].
    \end{equation}
\end{lemma}
\begin{proof}
    Apply Lemma \ref{lem:primedgraded} to the triples $(f,g,h)$ and $(f,h,g)$. The two calculations
    in the proof of the ungraded identity (\ref{Ass}) in Appendix A only re-index the double sums and
    use Lemma \ref{techLemma}. Repeating them with Lemma \ref{lem:techgraded} in place of
    Lemma \ref{techLemma}, every term acquires the additional factor $(-1)^{\epsilon_g\epsilon_h}$, so
    \begin{multline}
        \sum_{ij}{}^{'} (-1)^{i(q-1) + j(r-1)} ( f \circ_i g) \circ_j h = \\
        = (-1)^{(q-1)(r-1)+\epsilon_g\epsilon_h}
        \sum_{\lambda\mu}{}^{'} (-1)^{\lambda(r-1) + \mu(q-1)} ( f \circ_\lambda h) \circ_\mu g ,
    \end{multline}
    where on the right $\sum'$ is the primed sum for the triple $(f,h,g)$. Hence the left-hand side of
    (\ref{Assgraded}) equals
    \begin{equation}
        P(f,g,h)\,P(f,h,g)\,(-1)^{(q-1)(r-1)+\epsilon_g\epsilon_h}\big[(f \circ h) \circ g - f \circ (h \circ g)\big].
    \end{equation}
    Since $P(f,g,h)P(f,h,g) = (-1)^{(r-1)\epsilon_g + (q-1)\epsilon_h}$, the total sign is
    \begin{equation}
        (-1)^{(q-1)(r-1) + \epsilon_g\epsilon_h + (r-1)\epsilon_g + (q-1)\epsilon_h}
        = (-1)^{(q-1+\epsilon_g)(r-1+\epsilon_h)} = (-1)^{|g||h|}.
    \end{equation}
\end{proof}

Finally, the first lemma of Appendix A shows that the graded associator identity implies the
graded Jacobi identity. Its proof uses only (\ref{Ass}) and the graded antisymmetry of the bracket,
so it applies verbatim to (\ref{Assgraded}) with $p',q',r'$ replaced by $|f|,|g|,|h|$. This proves
Proposition \ref{prop:BRST}(a). On an admissible subspace, Lemma \ref{lem:analyticcont} applies verbatim to the identities of
Lemma \ref{lem:techgraded}, which differ from those of Lemma \ref{techLemma} only by signs.

\section{Domains compatibility verification} \label{sec: Appendix D}
We use repeatedly two consequences of the definition of $\mathcal{F}_n$: 
for $(x_1,\dots,x_n)\in\mathcal{F}_n$,
\begin{align}
    & r_{k-1,k} < r_{k-2,k} < \dots < r_{1,k}, && 2 \le k \le n, \label{F1}\\
    & r_{1,k} < r_{k,k+1}, && 2 \le k \le n-1. \label{F2}
\end{align}
In particular $r_{j,k} \le r_{1,k}$ for $j<k$, with equality only for $j=1$.

\begin{lemma} \label{lem:diameter}
    Let $(x_1,\dots,x_n) \in \mathcal{F}_n$ and put $\rho_k := r_{1,k}$ ($\rho_1 := 0$). Then
    $\rho_1 < \rho_2 < \dots < \rho_n$, and $\rho_k$ is the diameter of the set
    $\{x_1,\dots,x_k\}$:
    \begin{equation}
        \rho_k = \max_{1\le j<l\le k} r_{j,l}.
    \end{equation}
\end{lemma}
\begin{proof}
    By (\ref{F2}) and (\ref{F1}), $\rho_k = r_{1,k} < r_{k,k+1} \le r_{1,k+1} = \rho_{k+1}$
    for $k\ge 2$, and $\rho_1 = 0 < r_{12} = \rho_2$. For $1\le j<l\le k$, (\ref{F1}) gives
    $r_{j,l} \le r_{1,l} = \rho_l \le \rho_k$, and the maximum is attained at $(j,l) = (1,k)$.
\end{proof}

\begin{lemma}[Domains of compositions] \label{lem:domains}
    Let $p,q \ge 1$, $n = p+q-1$, $0 \le i \le p-1$ and $(x_1,\dots,x_n) \in \mathcal{F}_n$. Then:
    \begin{enumerate}
        \item[(a)] $(x_{i+1}, \dots, x_{i+q}) \in \mathcal{F}_q$;
        \item[(b)] $(x_1,\dots,x_i, x_{i+q}, \dots, x_n) \in \mathcal{F}_p$;
        \item[(c)] the points $x_{i+1},\dots,x_{i+q}$ lie in the ball of radius $r_{i+1,i+q}$
        around $x_{i+q}$, and all other points lie strictly outside it:
        \begin{equation} \label{separation}
            r_{k,i+q} \le r_{i+1,i+q} < r_{l,i+q} \qquad
            \text{for } i < k \le i+q \text{ and } l \notin \{i+1,\dots,i+q\}.
        \end{equation}
    \end{enumerate}
    Consequently every term of the series (\ref{compositionseries}) is defined and real analytic
    on $\mathcal{F}_{p+q-1}$. Applying the lemma twice, the same holds for all iterated
    compositions $(f\circ_i g)\circ_j h$ and $f\circ_i(g\circ_j h)$ appearing in Lemma
    \ref{techLemma}, on $\mathcal{F}_{p+q+r-2}$.
\end{lemma}
\begin{proof}
    If $q=1$ the statements (a), (b) are trivial and (c) is empty, so let $q\ge 2$.

    (a) Put $y_k = x_{i+k}$, $1\le k\le q$, and write $r^y$ for its distances. For
    $2\le k\le q$ we need
    $r^y_{1,k-1} < r^y_{k-1,k} < r^y_{k-2,k} < \dots < r^y_{1,k}$, where the first inequality
    is only required for $k\ge3$. The chain
    $r_{i+k-1,i+k} < \dots < r_{i+1,i+k}$ is a consecutive piece of (\ref{F1}) for the index
    $i+k$. For the first inequality, Lemma \ref{lem:diameter} and (\ref{F2}) for the index
    $i+k-1 \ge 2$ give
    \begin{equation}
        r^y_{1,k-1} = r_{i+1,i+k-1} \le \rho_{i+k-1} < r_{i+k-1,i+k} = r^y_{k-1,k}.
    \end{equation}

    (b) Put $z_k = x_{\sigma(k)}$, $1\le k\le p$, with $\sigma(k) = k$ for $k\le i$ and
    $\sigma(k) = k+q-1$ for $k>i$. The map $\sigma$ is strictly increasing. For the decreasing
    part of the chain (meaning (\ref{F1}) for $r^z_{j,k}$), $r^z_{j,k} = r_{\sigma(j),\sigma(k)}$ is strictly decreasing in $j<k$ by
    (\ref{F1}), since $\sigma$ is increasing. For the first inequality, let $3\le k\le p$. By
    (\ref{F1}) and Lemma \ref{lem:diameter},
    $r^z_{1,k-1} = r_{\sigma(1),\sigma(k-1)} \le \rho_{\sigma(k-1)}$. If $k \ne i+1$, then
    $\sigma(k) = \sigma(k-1)+1$, and (\ref{F2}) for the index $\sigma(k-1)\ge 2$ gives
    $\rho_{\sigma(k-1)} < r_{\sigma(k-1),\sigma(k)} = r^z_{k-1,k}$. If $k=i+1$ (so $i\ge 2$ and
    $\sigma(k-1) = i$, $\sigma(k) = i+q$), then by Lemma \ref{lem:diameter}, (\ref{F2}) for the
    index $i+q-1$, and (\ref{F1}),
    \begin{equation}
        \rho_i < \rho_{i+q-1} < r_{i+q-1,i+q} \le r_{i,i+q} = r^z_{k-1,k}.
    \end{equation}

    (c) The first inequality in (\ref{separation}) is (\ref{F1}) for the index $i+q$. If
    $l\le i$, then $r_{i+1,i+q} < r_{l,i+q}$ again by (\ref{F1}). If $l > i+q$, then by
    (\ref{F1}), (\ref{F2}) for the index $l-1\ge 2$, and Lemma \ref{lem:diameter},
    \begin{equation}
        r_{i+q,l} \ge r_{l-1,l} > \rho_{l-1} \ge \rho_{i+q} \ge r_{i+1,i+q}.
    \end{equation}

    For the last statement, the two maps
    \begin{equation}
        (x_1,\dots,x_n) \mapsto (x_{i+1},\dots,x_{i+q}), \qquad
        (x_1,\dots,x_n) \mapsto (x_1,\dots,x_i,x_{i+q},\dots,x_n)
    \end{equation}are linear, so each term of
    (\ref{compositionseries}) is a composition of real analytic maps. For iterated compositions,
    apply (a), (b) to $f\circ_i g \in \Omega^{p+q-1}(V)$ and $h$, and then once more to $f$ and $g$.
\end{proof}

\begin{rem}
    Part (c) is the geometric condition under which the expansion of the product of the
    operators at $x_{i+1},\dots,x_{i+q}$ around $x_{i+q}$ can be expected to converge in the
    presence of the remaining insertions. In fact more is true: by the last chain of
    inequalities, every later point $x_l$, $l>i+q$, is farther from $x_{i+q}$ than the diameter
    $\rho_{i+q}$ of the whole set $\{x_1,\dots,x_{i+q}\}$. Physically it means that in the expression $f\circ_i g$ the product of operators in $g$ from the perspective of $f$ can be treated as a single composite operator inserted at the point $x_{i+q}$.
\end{rem}

\end{appendices}

\end{document}